\documentclass[lettersize,journal]{IEEEtran}
\usepackage{amsmath,amssymb,amsfonts}
\usepackage{amsthm}
\usepackage{graphicx,cite,url,array}
\usepackage[caption=false,font=normalsize,labelfont=sf,textfont=sf]{subfig}
\theoremstyle{definition}
\newtheorem{proposition}{Proposition}

\newtheorem{theorem}[proposition]{Theorem}

\newtheorem{remark}[proposition]{Remark}

\begin{document}
\title{On the Physical Emulability of RIS-Assisted Over-the-Air Neural Computation}
\author{Mohamed Seif and Radwa Sultan%
\thanks{Mohamed Seif is with the Department of Computer Science and Engineering, Oakland University, Rochester, MI 48309, USA, and also with the Department of Electrical and Computer Engineering, Princeton University, Princeton, NJ 08544, USA. Email: mohamed2@oakland.edu.}%
\thanks{Radwa Sultan is with the Department of Electrical and Computer Engineering, Kennesaw State University, Marietta, GA 30060, USA. Email: rsultan7@kennesaw.edu.}}
\markboth{Under Review}{Seif and Sultan: Physical Emulability of RIS-Assisted Neural Computation}
\maketitle

\begin{abstract}
Wireless physical neural networks (WPNNs) exploit wireless propagation to perform neural computations directly in the
analog domain. However, the fundamental interplay between physical channel programmability, neural network emulation
fidelity, and inference reliability remains poorly understood. This letter investigates a reconfigurable intelligent surface
(RIS)-assisted WPNN incorporating analog nonlinear activation. We formulate an input-aware emulation problem and characterize
the fundamental limitations imposed by finite RIS size and phase-only control. We establish a necessary condition for
full local controllability and derive an idealized scaling law relating emulation distortion to physical programmability.
We further establish a classification reliability bound that accounts for channel emulation error, receiver noise, and
analog activation mismatch. Numerical results reveal a transition between noise-limited and emulability-limited
operating regimes, demonstrating the role of physical programmability in recovering digital inference performance.
\end{abstract}

\section{Introduction}
\IEEEPARstart{T}{raditional} wireless systems prioritize reliable data delivery over task execution~\cite{tan2026wireless}, routing signals through encoding, transmission, reconstruction, and separate inference stages even when only partial information is task-relevant. In resource-constrained edge networks, this task-agnostic pipeline creates substantial communication overhead, computational redundancy, and energy cost.

Task-oriented wave-domain computation resolves these inefficiencies by integrating communication with inference. In particular, wireless physical neural networks (WPNNs)~\cite{hua2026wireless, hua2026cnns, hua2026relay} extend over-the-air computation (OAC) by using programmable wireless propagation to perform neural transformations directly in the physical layer. Rather than acting as a passive conduit, the channel combines linear mixing with analog nonlinearities to compute during propagation, but faces key challenges in channel acquisition, nonlinear emulation, and physical training~\cite{hua2026wireless}. Prior works have explored CNN emulation via multi-RIS transceivers~\cite{hua2026cnns}, nonlinear relay and activation-integrated stacked-intelligent-metasurfaces (SIM) architectures~\cite{hua2026relay}, end-to-end RIS/SIM edge inference~\cite{stylianopoulos2026over}, multi-cell MIMO RIS-assisted over-the-air computation~\cite{xiao2025ris}, and distributed SIM-based semantic inference~\cite{li2026distributed}.

Despite these advances, whether physically realizable wireless mappings can faithfully emulate pretrained neural layers~\cite{reus2023airfc, chen2025multi}, and crucially, preserve their inference decisions, remains insufficiently understood. To bridge this gap, this letter investigates two core questions: $(1)$ when can an RIS-assisted channel reproduce a target neural transformation, and $(2)$ when does the resulting physical representation preserve the true-label decision? We answer both within a unified emulation-error framework by characterizing the degrees of freedom and structural limits of an RIS-assisted channel, and then deriving a sample-wise classification-reliability guarantee.

\begin{figure*}[t]
\centering
\includegraphics[width=0.8\textwidth]{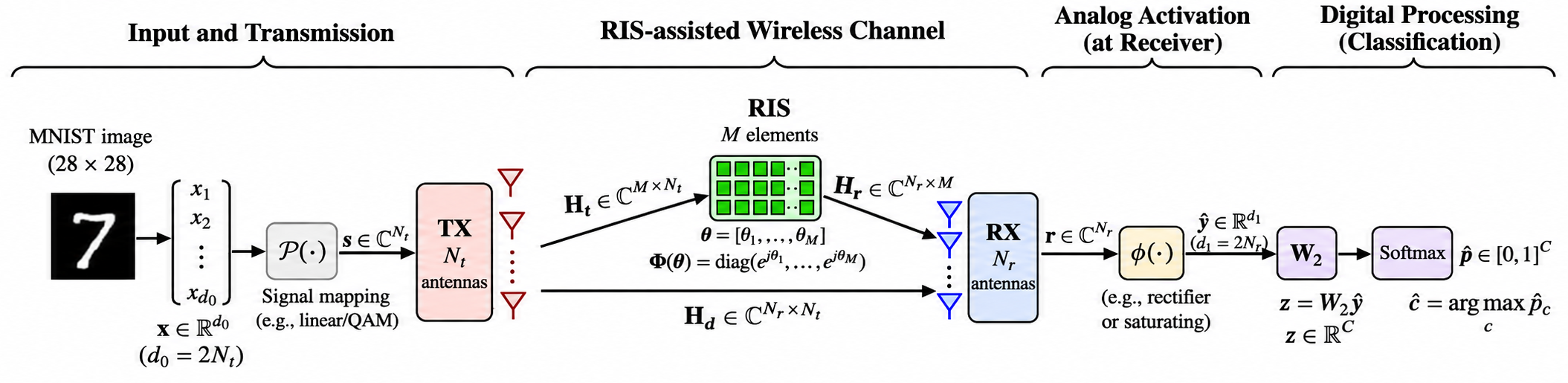}
\vspace{-0.1in}
\caption{RIS-assisted WPNN for image classification: wireless propagation and analog nonlinearity emulate the first layer before a fixed digital head.}
\label{fig:WPNN_single_link}
\end{figure*}

\section{System Model \& Problem Statement}
We consider an RIS-assisted WPNN for image classification. As illustrated in Fig.~\ref{fig:WPNN_single_link}, a vectorized input image is mapped to complex baseband signals and transmitted across a programmable wireless channel combining a direct link with an $M$-element passive RIS-assisted path. The WPNN aims to emulate a pretrained digital neural network, trained offline independently of instantaneous channel realizations, via analog signal propagation over the wireless medium. We first describe a representative digital network and then present its RIS-assisted WPNN realization.

\vspace{-0.1in}

\subsection{Digital Neural Network}
Consider an image classification task $\mathcal T:\mathbf x\mapsto y$ using a  bias-free single-hidden-layer feedforward neural network with pretrained weights $\mathbf W_1\in\mathbb R^{d_1\times d_0}$ and $\mathbf W_2\in\mathbb R^{C\times d_1}$, defined as $ \mathbf a=\mathbf W_1\mathbf x, \hspace{0.1in} \mathbf y=\phi_{d}(\mathbf a),$ where $\mathbf x\in\mathbb R^{d_0}$ is the vectorized input, $\phi_{d}(\cdot)$ is the hidden-layer activation function. This yields the digital logit:
\vspace{-0.3cm}
\begin{align}
\mathbf z(\mathbf x) =\mathbf W_2\phi_d(\mathbf W_1\mathbf x).
\label{eq:digital_logits}
\end{align}

\noindent With $C$ as the number of classes and $\mathbf p=\operatorname{softmax}(\mathbf z(\mathbf{x}))$, therefore,  $\hat y=\arg\max_c p_c$ is the predicted class with $p_c=e^{z_c}/\sum_{k=1}^C e^{z_k}$. 

In this work, we focus on characterizing the fundamental limitations of emulating the first linear transformation $\mathbf W_1$ through programmable wireless propagation. To this end, we adopt a real-valued equivalent channel representation, as detailed next.

\vspace{-0.1in}
\subsection{RIS-Assisted WPNN}

To investigate the physical realization of the first
digital neural layer, we consider the RIS-assisted
WPNN architecture illustrated in Fig.~\ref{fig:WPNN_single_link},
comprising an $N_t$-antenna transmitter, an $N_r$-antenna
receiver, and an $M$-element RIS. The corresponding
real-valued input and output dimensions are $d_0=2N_t$
and $d_1=2N_r$, respectively. The input
$\mathbf x\in\mathbb R^{d_0}$ is mapped to
$\mathbf s\in\mathbb C^{N_t}$, such that
$\mathbf x=[(\operatorname{Re}\mathbf s)^\top,
(\operatorname{Im}\mathbf s)^\top]^\top$.
The received complex baseband signal is $\mathbf r=\mathbf H(\boldsymbol\theta)\mathbf s+\mathbf n$,
where $\mathbf n\sim\mathcal{CN}(\mathbf 0,
\sigma^2\mathbf I_{N_r})$ is independent of the input, and
$\mathbf H(\boldsymbol\theta)=
\mathbf H_d+\mathbf H_r\boldsymbol\Phi(\boldsymbol\theta)\mathbf H_t$
denotes the RIS-assisted channel, with
$\boldsymbol\Phi(\boldsymbol\theta)=
\operatorname{diag}(e^{j\theta_1},\ldots,e^{j\theta_M})$
and $\theta_m\in[0,2\pi)$.
Here, $\mathbf H_d$, $\mathbf H_t$, and $\mathbf H_r$
denote the direct, Tx-to-RIS, and RIS-to-Rx channels,
respectively. Adopting the real-equivalent channel representation,
\begin{equation}
\widetilde{\mathbf H}(\boldsymbol\theta)
=
\begin{bmatrix}
\operatorname{Re}\mathbf H&-\operatorname{Im}\mathbf H\\
\operatorname{Im}\mathbf H&\operatorname{Re}\mathbf H
\end{bmatrix}
\in\mathbb R^{d_1\times d_0},
\label{eq:real_equivalent_channel}
\end{equation}
the physical preactivation vector is given by
$\widehat{\mathbf a}=
\widetilde{\mathbf H}(\boldsymbol\theta)\mathbf x+
\widetilde{\mathbf n}$, where
$\widetilde{\mathbf n}=
[(\operatorname{Re}\mathbf n)^\top,
(\operatorname{Im}\mathbf n)^\top]^\top
\sim\mathcal N(\mathbf 0,(\sigma^2/2)\mathbf I_{d_1})$.
The receiver applies a physically realizable analog
activation $\phi_a(\cdot)$, followed by the fixed digital
classification head $\mathbf W_2$.
Accordingly, the wireless logit is given by,
respectively,
\begin{align}
\widehat{\mathbf z}(\mathbf x)
&=\mathbf W_2\phi_a\left(
\widetilde{\mathbf H}(\boldsymbol\theta)\mathbf x
+\widetilde{\mathbf n}\right),
\label{eq:analog_logits}
\end{align}
with the corresponding wireless prediction
$\widehat c=\arg\max_c\widehat z_c(\mathbf x)$.
Thus, by comparing the digital and wireless logits, in (\ref{eq:digital_logits}) and (\ref{eq:analog_logits}), respectively, we can notice that programmable wireless propagation and analog
nonlinear processing jointly emulate the first digital
neural layer, while retaining the pretrained classification
head. The subsequent analysis characterizes the resulting physical emulation error and its impact on classification accuracy for Lipschitz-continuous analog activations.

\vspace{-0.1in}
\section{Physical Emulability and Classification Accuracy}
\label{sec:analysis}

Building on the WPNN system model introduced in the previous
section, we characterize the fundamental limits of emulating
pretrained neural transformations over programmable wireless
channels. Specifically, we distinguish structural limitations
inherent to complex linearity from controllability limitations
imposed by finite RIS degrees of freedom, and establish how
the resulting emulation error translates into classification
reliability guarantees.

\vspace{-0.1in}
\subsection{Physical Emulability}

For fixed propagation channels, let
$\widetilde{\mathcal H}
=\{\widetilde{\mathbf H}(\boldsymbol\theta):
\boldsymbol\theta\in[0,2\pi)^M\}$
denote the family of physically realizable channel matrices.
We quantify the fidelity of the physical transformation
to the pretrained weight matrix $\mathbf W_1$ by
\begin{align}
\mathcal E(\boldsymbol\theta)
\triangleq
\|\mathbf W_1-\widetilde{\mathbf H}(\boldsymbol\theta)\|_F^2,
\quad
\mathcal E^\star
\triangleq\min_{\boldsymbol\theta}\mathcal E(\boldsymbol\theta).
\label{eq:matrix_emulation}
\end{align}
For a given input $\mathbf x$, the preactivation mismatch
$\mathbf e(\mathbf x;\boldsymbol\theta)\triangleq
(\widetilde{\mathbf H}(\boldsymbol\theta)-\mathbf W_1)\mathbf x$
satisfies
$\|\mathbf e(\mathbf x;\boldsymbol\theta)\|_2^2
\leq\mathcal E(\boldsymbol\theta)\|\mathbf x\|_2^2$.

\smallskip
\noindent\textbf{Structural Limits.}
Complex-linear wireless propagation confines the
real-equivalent channel matrix to the subspace
\begin{equation}
\mathcal S_{\mathbb C}\triangleq
\left\{
\begin{bmatrix}
\mathbf A&-\mathbf B\\
\mathbf B&\mathbf A
\end{bmatrix}:
\mathbf A,\mathbf B\in\mathbb R^{N_r\times N_t}
\right\},
\label{eq:complex_space}
\end{equation}
whose real dimension $D_{\mathcal S_{\mathbb C}}
\triangleq 2N_rN_t=d_1d_0/2$ is only half that of
the ambient weight space.
Since $\widetilde{\mathcal H}\subseteq\mathcal S_{\mathbb C}$,
the minimum emulation error is fundamentally bounded by
the squared distance of $\mathbf W_1$ to
$\mathcal S_{\mathbb C}$, i.e.,
\begin{equation}
\mathcal E^\star\geq
\mathcal E_{\mathrm{str}}\triangleq
\|\mathbf W_1-\mathbf P_{\mathcal S}(\mathbf W_1)\|_F^2,
\label{eq:structural_floor}
\end{equation}
where $\mathbf P_{\mathcal S}(\mathbf W_1)
\triangleq\arg\min_{\mathbf Z\in\mathcal S_{\mathbb C}}
\|\mathbf W_1-\mathbf Z\|_F^2$ denotes the
Frobenius-orthogonal projection of $\mathbf W_1$ onto
$\mathcal S_{\mathbb C}$, representing its closest
complex-linear approximation.
Partitioning $\mathbf W_1$ into four blocks
$\{\mathbf W_{ij}\}_{i,j=1}^{2}$ of size $N_r\times N_t$,
structural compatibility with
\eqref{eq:real_equivalent_channel} requires
$\mathbf W_{11}=\mathbf W_{22}$ and
$\mathbf W_{12}=-\mathbf W_{21}$.
Evaluating the orthogonal projection yields
\begin{align}
\mathcal E_{\mathrm{str}}
=
\frac{1}{2}\|\mathbf W_{11}-\mathbf W_{22}\|_F^2
+
\frac{1}{2}\|\mathbf W_{12}+\mathbf W_{21}\|_F^2.
\label{eq:explicit_structural_floor}
\end{align}
\noindent Since $\mathcal E_{\mathrm{str}}=0$ if and only if
$\mathbf W_1\in\mathcal S_{\mathbb C}$, enforcing structural
compatibility during training eliminates this irreducible
error component, leaving the remaining emulation error
governed by physical channel programmability.

\vspace{+0.2cm}
\noindent\textbf{Local Controllability.}
To characterize the accessible channel perturbation
directions, define the Jacobian
\begin{equation}
\mathbf J(\boldsymbol\theta)\triangleq
\frac{\partial\operatorname{vec}
(\widetilde{\mathbf H}(\boldsymbol\theta))}
{\partial\boldsymbol\theta^{\mathsf T}}
\in\mathbb R^{d_0d_1\times M},
\label{eq:jacobian}
\end{equation}
whose rank $r(\boldsymbol\theta)\triangleq
\operatorname{rank}(\mathbf J(\boldsymbol\theta))$
quantifies the number of independent first-order
channel perturbation directions.
Its $m$th column is obtained by vectorizing the
real-equivalent representation of
$\partial\mathbf H(\boldsymbol\theta)/\partial\theta_m
=je^{j\theta_m}\mathbf h_{r,m}\mathbf h_{t,m}^{\mathsf T}$, where $\mathbf h_{r,m}$ and $\mathbf h_{t,m}^{\mathsf T}$
are the $m$th column of $\mathbf H_r$ and the $m$th row of $\mathbf H_t$, respectively.

Let $\mathbf H_{\mathrm{tar}}\triangleq
(\mathbf W_{11}+\mathbf W_{22}
+j(\mathbf W_{21}-\mathbf W_{12}))/2$
denotes the complex matrix associated with
$\mathbf P_{\mathcal S}(\mathbf W_1)$.
By projection orthogonality, for $\mathbf W_1\neq\mathbf 0$,
the emulation error admits the exact
decomposition
\small
\begin{equation}
\mathcal E(\boldsymbol\theta) =\underbrace{\mathcal E_{\mathrm{str}}}_{\text{Structural Limitation}}
+\underbrace{2
\left\|\mathbf H_{\mathrm{tar}}-\mathbf H_d
-\sum_{m=1}^{M}e^{j\theta_m}
\mathbf h_{r,m}\mathbf h_{t,m}^{\mathsf T}
\right\|_F^2}_{\text{Controllability Limitation}}.
\label{eq:normalized_emulation_decomposition}
\end{equation}

\normalsize
\noindent 
Eq.~\eqref{eq:normalized_emulation_decomposition}
separates the irreducible structural mismatch from
the phase-dependent mismatch within $\mathcal S_{\mathbb C}$;
only the latter can be mitigated through RIS phase control.

\smallskip

\vspace{-0.1cm}
\subsection{Local Emulation Error Sensitivity and RIS-Size Scaling}
\label{subsec:local}

Next, we analyze how accessible channel perturbations affect physical emulation fidelity and quantify its sensitivity to small RIS phase deviations. Around a nominal phase configuration
$\boldsymbol\theta_0$, a sufficiently small perturbation
$\Delta\boldsymbol\theta\in\mathbb R^M$ yields
$\operatorname{vec}\!\left(
\widetilde{\mathbf H}(\boldsymbol\theta_0+
\Delta\boldsymbol\theta)\right) \approx 
\operatorname{vec}\!\left(
\widetilde{\mathbf H}(\boldsymbol\theta_0)\right)
+\mathbf J_0\Delta\boldsymbol\theta, $
where $\mathbf J_0\triangleq\mathbf J(\boldsymbol\theta_0)$.
Defining the initial mismatch as
$\mathbf b_0\triangleq
\operatorname{vec}(\mathbf W_1-
\widetilde{\mathbf H}(\boldsymbol\theta_0))$,
the minimum residual under the unconstrained
linearized model is
\begin{equation}
\mathcal E_{\mathrm{loc}}^\star
\triangleq
\min_{\Delta\boldsymbol\theta\in\mathbb R^M}
\|\mathbf b_0-\mathbf J_0\Delta\boldsymbol\theta\|_2^2.
\label{eq:local_ls}
\end{equation}

\begin{proposition}[Local Emulation Error]
\label{prop:local_emulation}
Let $\mathbf P\triangleq\mathbf J_0\mathbf J_0^\dagger$
denote the orthogonal projector onto
$\operatorname{col}(\mathbf J_0)$, where
$\mathbf J_0^\dagger$ is the Moore--Penrose pseudoinverse.
Then,
\begin{equation}
\begin{aligned}
\mathcal E_{\mathrm{loc}}^\star
&=\|(\mathbf I-\mathbf P)\mathbf b_0\|_2^2 =\mathcal E_{\mathrm{str}}
+\|(\mathbf I-\mathbf P)\mathbf b_\parallel\|_2^2,
\end{aligned}
\label{eq:local_projection}
\end{equation}
where $\mathbf b_\parallel$ is the orthogonal projection
of $\mathbf b_0$ onto
$\operatorname{vec}(\mathcal S_{\mathbb C})$.
\end{proposition}

\begin{proof}
The minimum-norm solution of \eqref{eq:local_ls} is
$\Delta\boldsymbol\theta^\star=\mathbf J_0^\dagger\mathbf b_0$,
yielding the residual $(\mathbf I-\mathbf P)\mathbf b_0$.
Decompose $\mathbf b_0=\mathbf b_\parallel+\mathbf b_\perp$
into components parallel and orthogonal to
$\operatorname{vec}(\mathcal S_{\mathbb C})$.
Since $\operatorname{col}(\mathbf J_0)
\subseteq\operatorname{vec}(\mathcal S_{\mathbb C})$,
we have $\mathbf P\mathbf b_\perp=\mathbf 0$.
Moreover, $\|\mathbf b_\perp\|_2^2=\mathcal E_{\mathrm{str}}$.
The result follows from the orthogonality of
$(\mathbf I-\mathbf P)\mathbf b_\parallel$
and $\mathbf b_\perp$.
\end{proof}

\begin{remark}[Local RIS Controllability and Scaling]
\label{rem:controllability}
Since the columns of $\mathbf J(\boldsymbol\theta)$
are confined to $\operatorname{vec}(\mathcal S_{\mathbb C})$,
the dimension of the locally uncontrollable subspace
within $\operatorname{vec}(\mathcal S_{\mathbb C})$
satisfies
\begin{equation}
r(\boldsymbol\theta) -D_{ S_{\mathbb C}}
\geq (M- 2N_rN_t)_+,
\label{eq:local_scaling}
\end{equation}
where $(t)_+\triangleq\max\{t,0\}$.
Thus, $M\geq 2N_rN_t$ is necessary for full local
controllability, attained when $r(\boldsymbol\theta)=D_{ S_{\mathbb C}}$.
In this case, Proposition~\ref{prop:local_emulation}
yields $\mathcal E_{\mathrm{loc}}^\star
=\mathcal E_{\mathrm{str}}$ at the nominal configuration.
Hence, maintaining a fixed nonzero fraction of locally
controllable channel dimensions requires
$M=\Omega(N_rN_t)$.
Nevertheless, full local controllability neither
eliminates structural incompatibility nor guarantees
global realizability under the unit-modulus phase
constraints. To this end, we highlight a fundamental design trade-off:
\textit{increasing the antenna dimensions expands the space of
physically realizable transformations but necessitates
a proportional increase in RIS degrees of freedom to
sustain local controllability.}
\end{remark}

\subsection{From Emulation Error to True-Label Classification}
\label{subsec:classification}

We now investigate how physical channel emulation error, analog activation mismatch, and receiver noise jointly affect classification reliability in the RIS-assisted WPNN. Recall that $\phi_d(\cdot)$ and $\phi_a(\cdot)$ denote the pretrained digital activation function and its physical analog counterpart, respectively. In hardware, $\phi_a(\cdot)$ can be realized using nonlinear RF components such as saturating amplifiers or diode-based circuits, with the Rapp model~\cite{joung2014survey} serving as a standard example of amplitude-dependent analog nonlinearity.

Assuming that $\phi_a$ is globally
$L_a$-Lipschitz, the logit perturbation satisfies
\begin{equation}
\begin{aligned}
\|\widehat{\mathbf z}(\mathbf x)
-\mathbf z(\mathbf x)\|_2
\leq \|\mathbf W_2\|_2
\Big[
L_a\|\mathbf e(\mathbf x,\boldsymbol\theta)
+\widetilde{\mathbf n}\|_2
+\eta(\mathbf x)
\Big].
\end{aligned}
\label{eq:classification_logit_perturbation}
\end{equation}
Although this bound quantifies the aggregate
logit distortion, classification reliability
depends more directly on the separation between
the true-class logit and its competitors. To characterize how physical
emulation errors affect this separation, consider a
fixed labeled input $(\mathbf x,y)$, and let
$\mathbf w_k^{\mathsf T}$ denote row $k$ of $\mathbf W_2$,
with $\mathbf w_y\neq\mathbf w_k$ for all $k\neq y$.
We first define the activation mismatch
\begin{align}
\eta(\mathbf x)\triangleq\|\phi_a(\mathbf W_1\mathbf x)-\phi_d(\mathbf W_1\mathbf x)\|_2.
\label{eq:activation_mismatch}
\end{align}
The normalized digital and noiseless physical true-label margins are
\begin{align}
\rho_d(\mathbf x,y)\triangleq\min_{k\ne y}
\frac{z_y(\mathbf x)-z_k(\mathbf x)}{\|\mathbf w_y-\mathbf w_k\|_2}, \nonumber
%\label{eq:digital_margin}
\end{align}
\begin{align}
\rho_w(\mathbf x,y;\boldsymbol\theta)\triangleq\min_{k\ne y}
\frac{(\mathbf w_y-\mathbf w_k)^{\mathsf T}\phi_a(\widetilde{\mathbf H}(\boldsymbol\theta)\mathbf x)}{\|\mathbf w_y-\mathbf w_k\|_2}.
\label{eq:physical_margin}
\end{align}
The normalized margin $\rho_w$ gives the minimum signed Euclidean distance from the noiseless physical hidden representation to the pairwise decision hyperplanes separating the true class from competing classes. Thus, $\rho_w>0$ holds if and only if the noiseless physical classifier uniquely selects the true label $y$.

\begin{proposition}[Emulability-to-Margin Guarantee]
\label{prop:margin_link}
For any fixed input-label pair $(\mathbf x,y)$ and
RIS configuration $\boldsymbol\theta$, the noiseless
physical classification margin satisfies
\begin{align}
\rho_w(\mathbf x,y;\boldsymbol\theta)
&\geq \rho_d(\mathbf x,y)
-L_a\|\mathbf e(\mathbf x;\boldsymbol\theta)\|_2
-\eta(\mathbf x) \nonumber \\
&\geq \rho_d(\mathbf x,y)
-L_a\sqrt{\mathcal E(\boldsymbol\theta)}
\,\|\mathbf x\|_2-\eta(\mathbf x).
\label{eq:emulation_margin_link}
\end{align}
\end{proposition}

\begin{proof}
Let
$\mathbf h_d=\phi_d(\mathbf W_1\mathbf x)$
and
$\mathbf h_w=\phi_a(\widetilde{\mathbf H}
(\boldsymbol\theta)\mathbf x)$
denote the digital and noiseless physical hidden
representations, respectively.
By the triangle inequality and the
$L_a$-Lipschitz continuity of $\phi_a$, we get
\begin{align}
\|\mathbf h_w-\mathbf h_d\|_2
&\leq
\|\phi_a(\widetilde{\mathbf H}\mathbf x)
-\phi_a(\mathbf W_1\mathbf x)\|_2 \nonumber \\
&\quad \quad \quad+
\|\phi_a(\mathbf W_1\mathbf x)
-\phi_d(\mathbf W_1\mathbf x)\|_2 \nonumber \\
&\leq
L_a\|\mathbf e(\mathbf x;\boldsymbol\theta)\|_2
+\eta(\mathbf x).
\label{eq:hidden_rep_bound}
\end{align}
For any competing class $k\neq y$, the
Cauchy--Schwarz inequality yields
\begin{equation}
\begin{split}
\frac{(\mathbf w_y-\mathbf w_k)^{\mathsf T}
\mathbf h_w}
{\|\mathbf w_y-\mathbf w_k\|_2}\geq
\frac{(\mathbf w_y-\mathbf w_k)^{\mathsf T}
\mathbf h_d}
{\|\mathbf w_y-\mathbf w_k\|_2}
-\|\mathbf h_w-\mathbf h_d\|_2.
\end{split}
\end{equation}
Taking the minimum over $k\neq y$ and
applying \eqref{eq:hidden_rep_bound}
establishes the first inequality in
\eqref{eq:emulation_margin_link}.
The second follows from
\begin{equation}
\|\mathbf e(\mathbf x;\boldsymbol\theta)\|_2
\leq
\|\widetilde{\mathbf H}(\boldsymbol\theta)
-\mathbf W_1\|_F\|\mathbf x\|_2
=
\sqrt{\mathcal E(\boldsymbol\theta)}
\,\|\mathbf x\|_2.
\end{equation}
\end{proof}

\begin{remark}
Proposition~\ref{prop:margin_link} relates physical emulability to classification reliability by bounding the physical classification margin in terms of the emulation error and activation mismatch. Lowering the emulation error tightens this lower bound, though it does not necessarily raise the actual margin, which also depends on how the representation perturbation aligns with the classification boundaries. The certificate is sample-wise, with randomness coming only from receiver noise, and indicates that exact emulation is not required for reliable classification. 
\end{remark}

Building on the physical classification margin, we next establish a lower bound on the classification accuracy,
as formalized in the following theorem.
\begin{theorem}[Lower Bound on Classification Accuracy]
\label{thm:reliability}
For any fixed input-label pair $(\mathbf x,y)$,
RIS configuration $\boldsymbol\theta$, and noise
variance $\sigma^2>0$, the conditional probability
of correct classification satisfies
\begin{equation}
\begin{aligned}
P_{\mathrm{acc}}
&\triangleq
\Pr\{\widehat y=y\mid\mathbf x,y;\boldsymbol\theta\}\\
&\geq
F_{\chi^2_{d_1}}\left(
\frac{2[\rho_w(\mathbf x,y;\boldsymbol\theta)]_+^2}
{L_a^2\sigma^2}
\right)
\triangleq \underline P_{\mathrm{acc}},
\end{aligned}
\label{eq:physical_reliability}
\end{equation}
where $[t]_+\triangleq\max\{t,0\}$ and
$F_{\chi^2_{d_1}}(\cdot)$ denotes the CDF of a chi-square random
variable with $d_1$ degrees of freedom.
\end{theorem}

The resulting reliability guarantee is governed by
the interplay between the physical classification
margin, analog activation sensitivity, and receiver
noise. In particular, physical emulation fidelity
alone does not determine classification reliability;
rather, the induced feature distortions must be
assessed relative to the geometry of the decision
boundaries defined by $\mathbf W_2$.
To further understand the role of programmable
propagation, we differentiate the reliability
certificate with respect to the RIS phase $\theta_m$.
For $\rho_w>0$ and a unique minimizing class in
\eqref{eq:physical_margin}, we readily obtain
\begin{equation}
\frac{\partial\underline P_{\mathrm{acc}}}
{\partial\theta_m}
=
\underbrace{
\frac{2\rho_w^{d_1-1}}
{\Gamma(d_1/2)(L_a\sigma)^{d_1}}
\exp\left(-\frac{\rho_w^2}{L_a^2\sigma^2}\right)
}_{\mathcal S(\rho_w)}
\frac{\partial\rho_w}{\partial\theta_m},
\label{eq:ris_reliability_sensitivity}
\end{equation}
where $\mathcal S(\rho_w)$ captures the statistical
sensitivity of the reliability certificate to
variations in the physical classification margin.
Interestingly, for fixed $L_a$ and $\sigma$,
$\mathcal S(\rho_w)$ grows polynomially with
$\rho_w$ in the low-margin regime, attains its
maximum at $\rho_w^\star
=L_a\sigma\sqrt{\frac{d_1-1}{2}}$, and subsequently decays exponentially in
$\rho_w^2$, up to a polynomial factor.
Since $d_1=2N_r$, the critical margin scales as
$\Theta(L_a\sigma\sqrt{N_r})$.
This characterization suggests that, for comparable
physical margin sensitivities, RIS phase control
is most beneficial in the intermediate-margin
regime, whereas further improvements in physical
emulability yield diminishing marginal reliability
gains in the high-margin regime.

\begin{proof}
Let
$\mathbf h_w=\phi_a(
\widetilde{\mathbf H}(\boldsymbol\theta)
\mathbf x)$
denote the noiseless physical hidden
representation, and define its noisy
counterpart as
$\widehat{\mathbf h}_w
=
\phi_a(
\widetilde{\mathbf H}(\boldsymbol\theta)
\mathbf x+\widetilde{\mathbf n})$. For any competing class $k\neq y$, recall that $\mathbf v_{yk}\triangleq \mathbf w_y-\mathbf w_k$. The corresponding pairwise logit
difference can be bounded as follows:
\begin{align}
\widehat z_y-\widehat z_k
&=
\mathbf v_{yk}^{\mathsf T}
\widehat{\mathbf h}_w =
\mathbf v_{yk}^{\mathsf T}\mathbf h_w
+\mathbf v_{yk}^{\mathsf T}
(\widehat{\mathbf h}_w-\mathbf h_w) \nonumber \\
&\geq
\mathbf v_{yk}^{\mathsf T}\mathbf h_w
-\|\mathbf v_{yk}\|_2
\|\widehat{\mathbf h}_w-\mathbf h_w\|_2 \nonumber \\
&\geq
\|\mathbf v_{yk}\|_2
\left(
\rho_w(\mathbf x,y;\boldsymbol\theta)
-L_a\|\widetilde{\mathbf n}\|_2
\right),
\label{eq:noisy_pairwise_margin}
\end{align}
where the first inequality follows
from Cauchy--Schwarz and the second follows
from the assumption that $\phi_a$ is $L_a$-Lipschitz, i.e.,  $\|\widehat{\mathbf h}_w-\mathbf h_w\|_2
\leq L_a\|\widetilde{\mathbf n}\|_2$, and the definition of $\rho_w$.
Consequently, when $\rho_w>0$, the true-label logit exceeds every
competing logit whenever $L_a\|\widetilde{\mathbf n}\|_2
< \rho_w(\mathbf x,y;\boldsymbol\theta)$. Thus, the misclassification event is
contained in the event, i.e., $\|\widetilde{\mathbf n}\|_2
\geq\rho_w/L_a$, yielding $\Pr\{\widehat y\neq y\mid
\mathbf x,y;\boldsymbol\theta\} \leq
\Pr\left\{ \|\widetilde{\mathbf n}\|_2 \geq{\rho_w}/{L_a}\right\}$. Since $\widetilde{\mathbf n}\sim
\mathcal N(\mathbf 0, \frac{\sigma^2}{2}\mathbf I_{d_1})$,
we have ${2\|\widetilde{\mathbf n}\|_2^2}/
{\sigma^2} \sim\chi^2_{d_1}$. Substituting this distribution into
the preceding probability bound
establishes \eqref{eq:physical_reliability}
for $\rho_w>0$.
For $\rho_w\leq0$, the right-hand side
of \eqref{eq:physical_reliability}
equals zero, and the inequality
holds trivially.
\end{proof}

\begin{figure*}[t]
    \centering
    \subfloat[]{%
        \includegraphics[ height=0.21\textheight, width=0.48\textwidth]
        {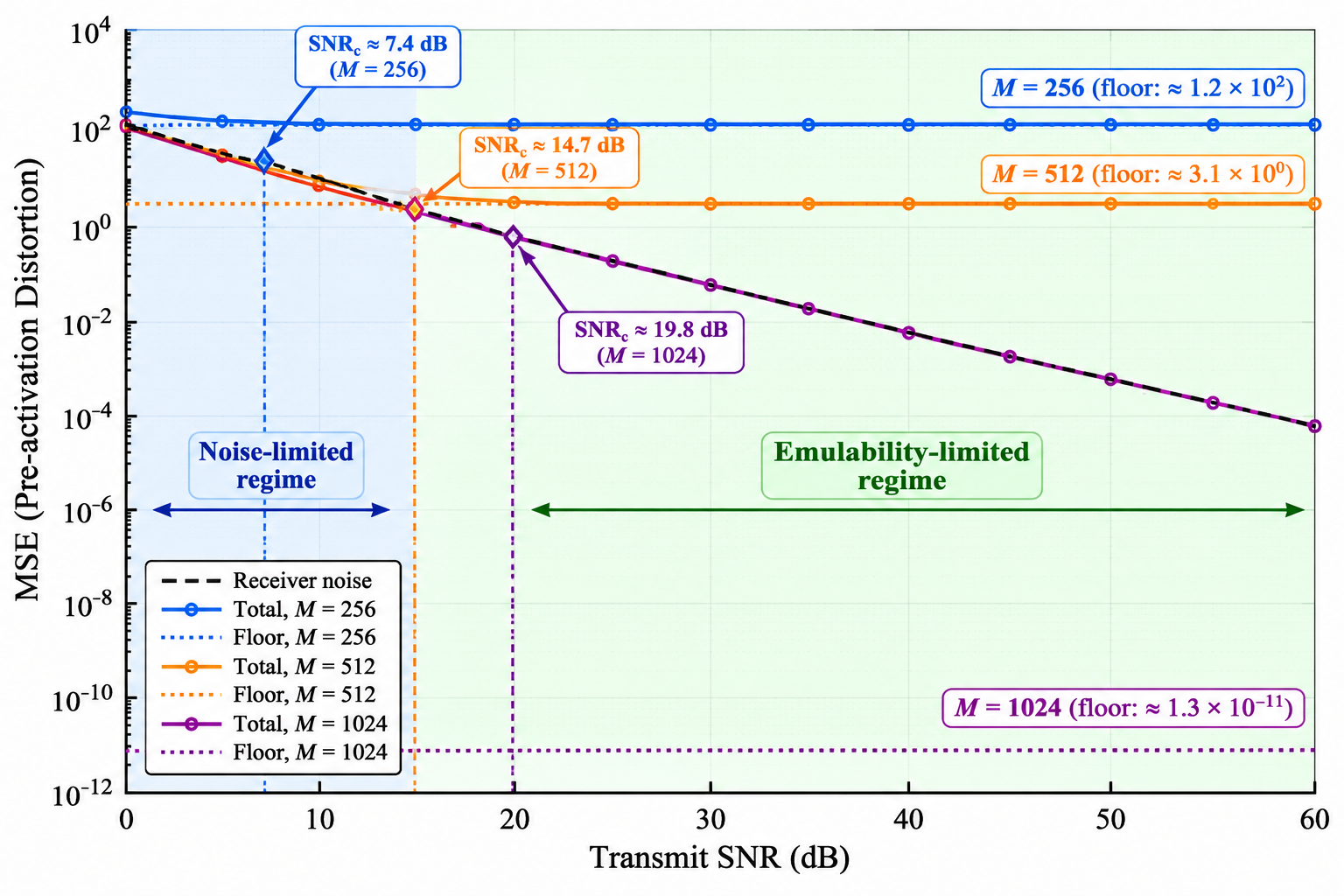}
        \label{fig:preactivation_mse}}
    \hfill
    \subfloat[]{%
        \includegraphics[ height=0.21\textheight, width=0.48\textwidth]
        {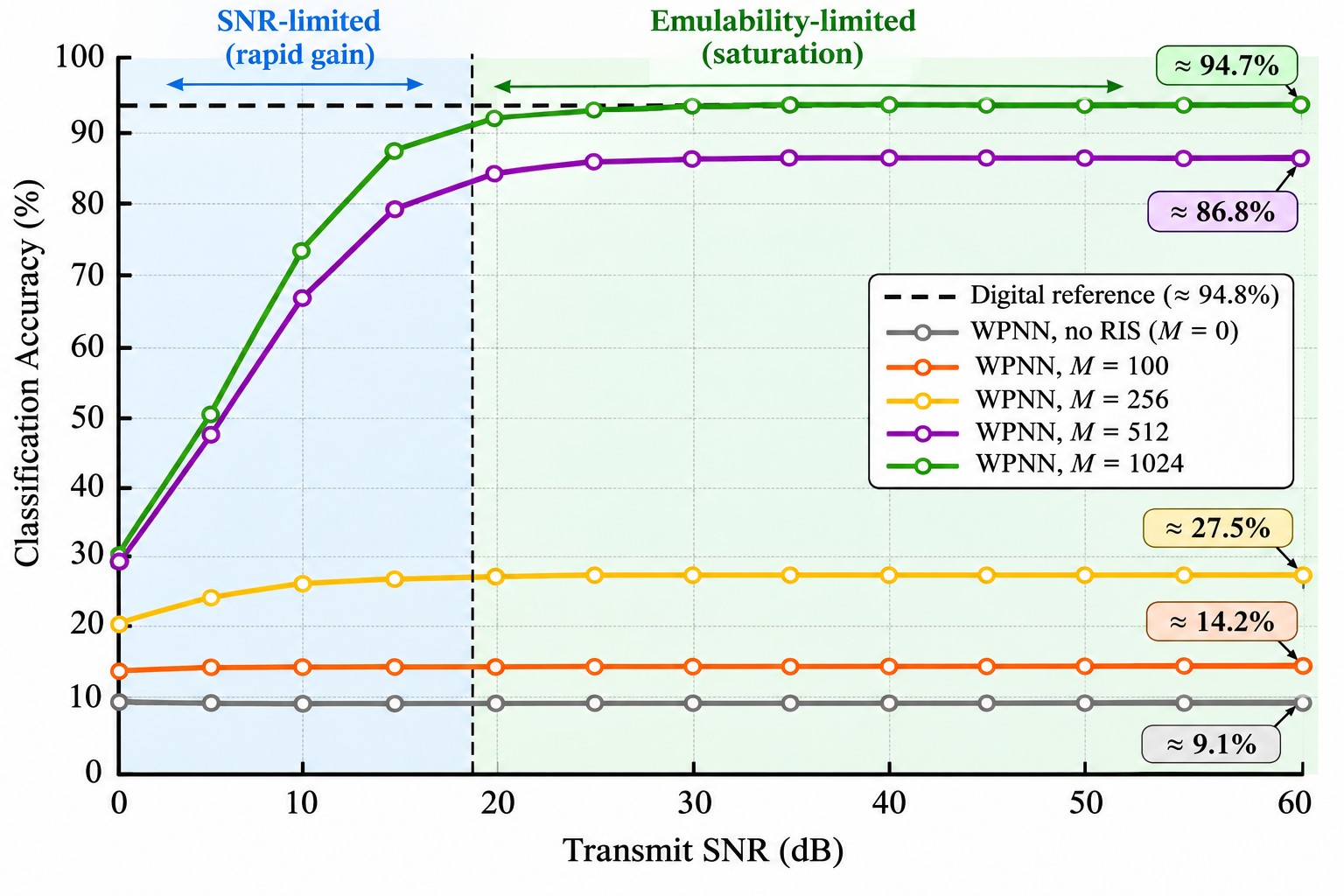}
        \label{fig:accuracy_vs_snr}}
    \caption{Impact of physical programmability on computation
fidelity and classification performance of RIS-assisted WPNNs on the MNIST dataset:
(a) preactivation MSE versus transmit SNR, highlighting the transition between noise-limited and emulability-limited
regimes; (b) classification accuracy versus transmit SNR for different numbers of RIS elements $M$.}
    \label{fig:numerical_results}
\end{figure*}

\vspace{-0.18in}
\section{Numerical Results}
\label{sec:numerical_results}

We evaluate the proposed model to investigate how physical
programmability governs computation fidelity and its
translation into classification performance.

\smallskip
\noindent\textbf{Experimental Setup:}
We consider $N_t=32$ transmit and $N_r=8$ receive antennas.
Given a vectorized MNIST image $\mathbf u\in\mathbb R^{d_{\mathrm{in}}}$ with $d_{\mathrm{in}}=784$, we normalize its energy as
$\mathbf x=\sqrt{P_{\mathrm{tx}}}\mathbf u/ \max\{\|\mathbf u\|_2,\varepsilon_0\}$, where $\varepsilon_0>0$ ensures numerical stability. To preserve input dimensionality, $\mathbf x$ is zero-padded and partitioned into $T=\lceil 784/(2N_t)\rceil=13$ blocks $\{\mathbf x_t\}_{t=1}^{T}$, each mapped to a complex transmit vector $\mathbf s_t\in\mathbb C^{N_t}$ satisfying $\sum_{t=1}^{T}\Vert{}\mathbf s_t\Vert{}_2^2\leq P_{\mathrm{tx}}$.  The resulting preactivation passes through the analog activation and fixed digital classification head. Both classifiers use the Rapp model~\cite{joung2014survey}, $g(v)=v[1+(\vert{}v\vert{}/A_{\mathrm{sat}})^{2p}]^{-1/(2p)}$ with $A_{\mathrm{sat}}=1$ and $p=2$ ($L_a=1$ at unit small-signal gain), and the digital reference network is trained with Adam (learning rate $10^{-3}$, batch size $256$, $50$ epochs).

The direct channel follows Rician fading, $\mathbf H_d=\sqrt{K_d/(K_d+1)}\overline{\mathbf H}_d+\sqrt{1/(K_d+1)}\widetilde{\mathbf H}_d$, with a $3$~dB Rician factor and $\Vert{}\overline{\mathbf H}_d\Vert{}_F^2=N_rN_t$; entries of $\widetilde{\mathbf H}_d$, $\mathbf H_t$, and $\mathbf H_r$ are i.i.d.\ $\mathcal{CN}(0,1)$. For each channel realization and RIS size, the RIS configurations $\widehat{\boldsymbol\Theta}=\{\widehat{\boldsymbol\theta}_t\}_{t=1}^{T}$ are obtained by numerically minimizing \eqref{eq:matrix_emulation} across weight submatrices. With nominal transmit SNR $\mathrm{SNR}_{\mathrm{tx}}\triangleq P_{\mathrm{tx}}/\sigma^2$ and $P_{\mathrm{tx}}=1$, $\sigma^2$ is varied while holding the channels and optimized RIS configurations fixed, and all wireless metrics are averaged over $20$ independent channel realizations.

\smallskip
\noindent\textbf{Preactivation Distortion and Operating Regimes:}
Fig.~\ref{fig:numerical_results}(a) illustrates the
interplay between physical emulation distortion and
receiver noise for different RIS sizes.
It can be readily shown that, the average preactivation MSE admits the following decomposition
  $  \mathrm{MSE}_{\mathrm{pre}}
    =
 {\overline{\mathcal E}_{\mathrm{pre}}}
    +
    \left(TN_rP_{\mathrm{tx}}\right)/ \left(\mathrm{SNR}_{\mathrm{tx}}\right) $,
where $\overline{\mathcal E}_{\mathrm{pre}}$ denotes
the average accumulated noiseless preactivation error
$\|\sum_{t=1}^{T}
(\widetilde{\mathbf H}(\widehat{\boldsymbol\theta}_t)
-\mathbf W_{1,t})\mathbf x_t\|_2^2$.
For $\overline{\mathcal E}_{\mathrm{pre}}>0$,
the crossover between the noise- and emulability-limited
regimes occurs at
$\mathrm{SNR}_c=TN_rP_{\mathrm{tx}}/
\overline{\mathcal E}_{\mathrm{pre}}$.

For $M=512$, the crossover occurs at roughly $14.7$~dB, above which residual emulation distortion dominates. Lowering $M$ to $256$ shifts this crossover to a lower SNR, whereas raising $M$ to $1024$ keeps the system in the noise-limited regime across the entire SNR range studied. These findings highlight a key distinction between communication and computation fidelity: higher SNR reduces receiver noise, but cannot remove residual physical emulation distortion. Greater physical programmability lowers the distortion floor and widens the SNR range over which higher SNR improves performance.

\smallskip
\noindent\textbf{From Physical Emulability to Classification Performance:}
Fig.~\ref{fig:numerical_results}~(b) shows how stronger physical emulability improves classification accuracy. For this antenna setup, the complex-linear transformation space has dimension $D \triangleq D_{S_{\mathbb C}}=2N_rN_t=512$. In the \emph{underactuated} regime ($M<D$), accuracy gains with higher SNR are limited because insufficient physical programmability dominates. At $M=D$, the wireless classifier reaches roughly $87\%$ accuracy at high SNR, and raising the programmability ratio to $M/D=2$ brings it close to the digital reference accuracy of about $95\%$. By contrast, the non-RIS baseline ($M=0$) stays near random guessing. These observations align with Proposition~\ref{prop:margin_link}, where smaller physical emulation distortion tightens the lower bound on the physical classification margin. Notably, matching digital classification accuracy does not require exact physical emulation when residual distortions remain small relative to the classification margins. Overall, Figs.~\ref{fig:numerical_results}~(a) and (b) show that physical programmability, rather than link quality alone, governs reliable over-the-air neural computation.

\smallskip
\noindent\textbf{Latency--Programmability Trade-off:}
Beyond computation fidelity, physical programmability
also governs the achievable spatial parallelism.
Combining $T=\lceil d_{\mathrm{in}}/(2N_t)\rceil$
with the necessary condition $M\geq 2N_tN_r$
for full local controllability of each transformation
block yields $T\geq\lceil d_{\mathrm{in}}N_r/M\rceil$.
For $d_{\mathrm{in}}=784$ and $N_r=8$, increasing
$M$ from $512$ to $1024$ reduces this lower bound
from $13$ to $7$ channel uses.
Thus, greater physical programmability can accommodate
more transmit antennas, reducing computation latency
while satisfying the necessary condition for full
local controllability.

\vspace{-0.12in}

\section{Conclusion and Future Work}
\label{sec:conclusion}

We investigated the physical emulability of pretrained neural
networks through RIS-assisted wireless propagation with analog
nonlinear activation. Our analysis characterized the fundamental
limitations imposed by complex-linear propagation and finite
RIS degrees of freedom, establishing their implications for
emulation fidelity and classification reliability. Numerical
results revealed a transition between noise-limited and
emulability-limited regimes, highlighting the importance of
physical programmability beyond conventional link quality.
In particular, full local controllability does not guarantee
exact emulation, nor is exact emulation necessary for reliable
classification. We further identified a trade-off between
physical programmability and computation latency.
Future work will extend the framework to multi-hop and
multi-layer wireless architectures, with emphasis on
classification-aware channel optimization and experimental
hardware validation.

\vspace{-0.15in}
\bibliographystyle{IEEEtran}
\bibliography{references}
\end{document}